\documentclass[prd,preprint,superscriptaddress,preprintnumbers,nofootinbib]{revtex4}
\usepackage{graphicx}
\usepackage{epsfig}
\usepackage{bm}
\usepackage{latexsym,amssymb,amsmath,amssymb,wasysym,float}

\usepackage{color}

\usepackage{scrextend}
\usepackage{mathrsfs}
\usepackage{enumitem}

\newcommand{\postscript}[2]{\setlength{\epsfxsize}{#2\hsize}
   \centerline{\epsfbox{#1}}}

\usepackage[usenames,dvipsnames]{xcolor}
\definecolor{orange}{cmyk}{0,0.5,1,0}
\definecolor{rossoCP3}{cmyk}{0,.88,.77,.40}
\definecolor{graa}{rgb}{0.8,0.8,0.8}
\definecolor{blaa}{rgb}{0.2,0.2,0.6}

\definecolor{darkgreen}{rgb}{0.,0.6,0.}

\begin{document}

\preprint{MPP-2026-232}

\vskip1cm

\title{\color{rossoCP3} Primordial Black Holes and Fading Dark Sector in the DESI Era}

\author{\bf Luis A. Anchordoqui}

\affiliation{Department of Physics and Astronomy,\\  Lehman College, City University of
  New York, NY 10468, USA
}

\affiliation{Department of Physics,\\
 Graduate Center,  City University of
  New York,  NY 10016, USA
}

\affiliation{Department of Astrophysics,\\
 American Museum of Natural History, NY
 10024, USA
}

\author{\bf Dieter\nolinebreak~L\"ust}

\affiliation{Max--Planck--Institut f\"ur Physik, \\ 
 Werner--Heisenberg--Institut, 85748 Garching, Germany}

\affiliation{Arnold Sommerfeld Center for Theoretical Physics, 
Ludwig-Maximilians-Universit\"at M\"unchen,
80333 M\"unchen, Germany
}

\begin{abstract}
\noindent The dark dimension scenario connects the observed smallness of dark energy to the existence of a mesoscopic extra spatial dimension of micron size. Within this framework, the cosmological drift of a quintessence field dynamically expands the extra dimension, inducing an exponential coupling between dark matter and dark energy (a model dubbed  the fading dark sector) that naturally accounts for the apparent phantom-like dark energy behavior favored by recent DESI observations. While Kaluza--Klein (KK) towers have been invoked as the primary dark matter candidates, herein we demonstrate that five-dimensional primordial black holes (PBHs) with Schwarzschild radii smaller than a micron offer a compelling alternative, because their four-dimensional Einstein-frame mass inherits a direct exponential coupling to the rolling radion. By considering a low reheating temperature of roughly $6~{\rm MeV}$, thermal freeze-in of bulk graviton states is sufficiently suppressed so that PBHs dominate the dark matter abundance. We show that this PBH-quintessence coupled dark sector successfully reproduces DESI's fading dark matter cosmology without relying on rapid KK tower cascades, and remains fully consistent with all current astrophysical, cosmological, and short-range fifth-force bounds for a compactification radius of $R \sim  0.1~\mu {\rm m}$.
\end{abstract}

\maketitle

\section{Introduction}

The Swampland program seeks to distinguish low-energy effective field theories (EFTs) that admit a consistent ultraviolet completion in quantum gravity from those that do not~\cite{Vafa:2005ui}. Applied to the observed smallness of the dark energy density $\Lambda \sim 10^{-120}\,M_p^4$~\cite{Planck:2018vyg},  two foundational swampland principles, the distance conjecture~\cite{Ooguri:2006in} and the anti-de Sitter (AdS) distance conjecture~\cite{Lust:2019zwm}, work together to uniquely single out a mesoscopic extra spatial dimension of micron size, known as the \emph{dark dimension}~\cite{Montero:2022prj}\footnote{The case of two large dark dimensions was discussed 
in~\cite{Anchordoqui:2025nmb}
and it is more constrained. But the entire discussion of this paper on fading primordial black holes can be also generalized to the two dark dimension scenario.}. 
Specifically, the distance conjecture predicts an infinite tower of light states becoming exponentially massless as a scalar modulus traverses large geodesic distances in field space, while the AdS distance conjecture (extended to positive vacuum energy) dictates that the limit $\Lambda \to 0$ lies at infinite distance in field space and must be accompanied by an infinite tower of light states with characteristic mass scale $m \sim |\Lambda|^{a}$, with $a = 1/4$ saturated in the quasi-de Sitter regime. Combining these two conjectures with observational constraints from short-range gravity tests~\cite{Lee:2020zjt,Tan:2020vpf} fixes the Kaluza--Klein (KK) mass scale directly to the dark energy scale via $m_{\text{KK}} \sim R^{-1} \sim \Lambda^{1/4} \sim \mathcal{O}(\text{eV})$, while placing the fundamental five-dimensional (5D) reduced Planck scale at an intermediate scale $M_5 \sim \Lambda^{1/12} M_p^{2/3} \sim 10^{9}\text{--}10^{10}~{\rm GeV}$~\cite{Montero:2022prj}.

Beyond addressing the cosmological hierarchy problem, this geometry naturally unifies the dark sector by providing a colosseum for dark matter contenders.
In particular, the tower of bulk KK excitations propagating along the compact extra dimension emerge as an unavoidable dark matter candidate due to their universal coupling to Standard Model fields~\cite{Gonzalo:2022jac,Vafa:2026ccm}. The ``dark-to-dark'' decays governing the KK mode dynamics offer a concrete realization of the dynamical dark matter framework~\cite{Dienes:2011ja}. Complementary to the KK towers, we  proposed elsewhere~\cite{Anchordoqui:2022txe} that primordial black holes with Schwarzschild radius smaller than a micron could also be compelling dark matter candidates.

Crucially, the swampland de Sitter  conjecture~\cite{Obied:2018sgi} also suggests that positive vacuum energy cannot be strictly constant, implying that dark energy is driven by a rolling scalar quintessence field $\phi$~\cite{Agrawal:2018own}. In the dark dimension scenario, the cosmological drift of $\phi$ dynamically varies the physical radius $R(\varphi)$ of the extra dimension via the radion modulus $\varphi$. Because the masses of bulk and localized states depend on the compactification geometry, an expanding extra dimension causes the effective dark matter mass to decrease exponentially as
\begin{equation}
m_{\text{DM}}(\phi) = m_0 \exp(-c'\phi/M_p)
\end{equation}
while the dark energy potential rolls 
\begin{equation}
  V(\phi) = V_0 \exp(-c\phi/M_p) \, ,
\end{equation}
with $c'>0$ and where $m_0$ and $V_0$ are normalization constants~\cite{Bedroya:2025fwh, Obied:2026flz}. This \emph{fading dark matter} mechanism, originally introduced in~\cite{Agrawal:2019dlm}, provides a natural explanation for recent cosmological observations from the Dark Energy Spectroscopic Instrument (DESI)~\cite{DESI:2025zgx}.\footnote{Earlier works have explored exponential and Yukawa couplings between quintessence and dark matter in~\cite{Amendola:1999dr,Amendola:1999er,Comelli:2003cv,Farrar:2003uw,Anchordoqui:2007sb,Miranda:2017rdk}. The numerical predictions in~\cite{Bedroya:2025fwh, Obied:2026flz}, generated with {\tt CLASS}~\cite{Blas:2011rf,Lesgourgues:2011rh}, are cross-validated against independent {\tt CAMB}~\cite{Lewis:1999bs} simulations in~\cite{Li:2026xaz}. These two independent simulations support the fading dark matter model of~\cite{Agrawal:2019dlm} that is specified by two $\mathcal{O}(1)$ parameters, $(c, c')$, which characterize the logarithmic derivatives of the dark energy and dark matter densities with respect to the field in Planck units.}  Rather than requiring an unphysical phantom crossing ($w < -1$) in the dark energy equation of state, the apparent phantom-like behavior favored by DESI DR2 and supernova datasets emerges directly from the late-time depletion of the dark matter mass as the dark dimension expands. For conserved comoving dark matter number, the effective potential is
\begin{equation}
 V_{\rm eff}(\phi,a)=V_0\ e^{-c\phi/M_p}+a^{-3}\rho_0^{\rm DM} \ e^{-c'\phi/M_p},
\end{equation}
where $\rho_0^{\rm DM}$ is the reference comoving density at $\phi=0$. 
We orient the radion $\varphi$ and the light quintessence field $\phi$ such that expansion of the dark dimension corresponds to $\Delta\varphi,\Delta\phi>0$, taking positive field values and positive excursions on the leading fading trajectory (the field may reverse at late times). 
Then the  DESI-based best-fit branch discussed in Refs.~\cite{Bedroya:2025fwh,Obied:2026flz} has negative $c$ and positive $c'$, corresponding to an increasing scalar potential and fading dark matter. We retain both signs of $c$ in the following analysis. But the negative-$c$ branch is particularly interesting because the dark matter contribution can drive uphill scalar evolution. Indeed,
\begin{equation}
 \ddot\phi+3H\dot\phi=(cV+c'\rho_{\rm DM})/M_p \,,
\end{equation}
where $H$ is the Hubble parameter and dot denotes derivative with respect to cosmic time $t$. For $c<0$, the source is positive when $c'\rho_{\rm DM}>|c|V$. 

Coupled quintessence models further alleviate the cosmological neutrino mass tension~\cite{Loverde:2024nfi,Craig:2024tky,Green:2024xbb,Elbers:2024sha,Jiang:2024viw,Elbers:2025vlz} arising from recent DESI baryon acoustic oscillation measurements by allowing energy transfer from dark matter to dark energy, which reduces the late-time cold dark matter abundance and accommodates larger total neutrino masses within $2\sigma$ of oscillation lower bounds without requiring phantom crossing of $\phi$~\cite{Li:2026mbh}. Within the underlying dark dimension framework, naturally small neutrino masses emerge without high-scale seesaw mechanisms as right-handed neutrinos propagate through the micron-scale 5D  bulk, suppressing their brane-localized Yukawa couplings by the extra-dimensional volume~\cite{Montero:2025hye}, a geometric mechanism originally formulated in large extra dimension models~\cite{Dienes:1998sb,Arkani-Hamed:1998wuz,Dvali:1999cn}. Moreover, avoiding cosmological pitfalls (such as overclosing the Universe, disrupting Big Bang nucleosynthesis via excessive relativistic degrees of freedom, or distorting the cosmic microwave background~\cite{Abazajian:2000hw}) requires introducing bulk Majorana masses above 100~GeV, which decouple the lightest KK sterile neutrino states from thermal production and late decays in the early universe~\cite{Anchordoqui:2026ret}.

However realizing this coupled fading dark sector requires careful accounting of the bulk degrees of freedom. While thermal freeze-in in the early universe predominantly populates the massive spin-2 KK graviton tower via universal gravitational couplings to the Standard Model brane~\cite{Gonzalo:2022jac}, spin-2 KK gravitons are tightly constrained by late-time astrophysical and cosmological bounds on their decays and kick velocities~\cite{Law-Smith:2023czn,Obied:2023clp}. Moreover, a dynamical dark sector governed by KK tower cascades requires a fast-evolving mass scale following $m_n(t) \propto t^{-2/7}$, where $m_n = n m_{\text{KK}}$ is the mass of the level-$n$ KK mode. Restricting the 5D effective theory to two derivatives slows the graviton cascade rate and  steepens this scaling to $m_n(t) \propto t^{-2/3}$~\cite{Lee:2026myr,Langhoff:2026wiz}. While higher-derivative terms may resolve this issue, it was noted in~\cite{Vafa:2026ccm} that dark gravitons could decay rapidly into a quintessence KK tower. If this were the case, the resulting scalar cascade would maintain the $t^{-2/7}$ evolution. 

In this paper, we demonstrate that PBH dark matter provide an alternative appealing geometric probe of the dark dimension's rolling radius, as their 4D Einstein-frame mass inherits an exponential coupling directly from the 5D radion.
In particular, a dark sector composed of PBHs coupled to the quintessence field is especially appealing because it circumvents these stringent dynamical requirements on the KK tower. For a low initial universe temperature of $T_i \sim 6~\text{MeV}$, thermal freeze-in of the bulk states is sufficiently suppressed so that the dark matter budget is dominated by PBHs rather than a rapidly cascading KK graviton tower. Consequently, the cosmological evolution of the dark sector no longer relies on maintaining a fast-evolving $m_n(t) \propto t^{-2/7}$ intra-tower cascade, avoiding late-time radiative decay signatures and structure-disruption bounds without invoking higher-derivative operators or secondary scalar cascades. Furthermore, as shown in Fig.~1 of~\cite{Langhoff:2026wiz}, a compactification radius of $R \sim 0.1~\mu\text{m}$ remains completely consistent with all current astrophysical, cosmological, and short-range fifth-force data, establishing a fully viable parameter space where PBHs act as stable dark matter coupled to the rolling radion.

The remainder of this paper is organized as follows. In Sec.~\ref{sec:2}, we present the 5D spacetime setup and perform the KK dimensional reduction of the 5D Einstein--Hilbert action to obtain the canonical 4D Einstein-frame radion action. In Sec.~\ref{sec:3}, we derive the worldline action for localized 5D PBHs, establishing their universal exponential mass coupling $\beta_{0} = 1/\sqrt{6}$ to the radion and the resulting dark-sector fifth force. In Sec.~\ref{sec:4}, we introduce a second modulus to construct a two-field effective Lagrangian; by rotating to the light quintessence trajectory, we show how the dark matter coupling is suppressed to $c' \simeq 0.05$ while preserving $\mathcal{O}(1)$ de Sitter potential slopes and linking radion drift to the co-evolution of the extra-dimensional radius and PBH mass. In Sec.~\ref{sec:5}, we generalize the analysis to ($5+n$)-dimensional compactifications along constant-volume trajectories, in which a contracting  $n$-dimensional internal space offsets the expanding dark dimension, to obtain the effective mass coupling for black holes spanning intermediate horizon scales. In Sec.~\ref{sec:6}, we examine the KK graviton spectrum and establish the regimes of validity for the 4D zero-mode effective field theory across cosmological and near-horizon scales, confirming that long-lived 5D PBHs dominate the dark matter abundance over thermally produced KK gravitons. The paper wraps up in Sec.~\ref{sec:7} with some conclusions. All standard geometric derivations are collected in Appendix~\ref{app:derivation}. In Appendix~\ref{app:b} we summarize the fading black hole relations.

\section{5D Spacetime Setup}
\label{sec:2}

Consider a 5D spacetime with four non-compact coordinates $x^{\mu}$ ($\mu = 0,1,2,3$) and one compact circular extra dimension $y \in [0, 2\pi R_0)$ parameterized by a dynamical radion field $\varphi(x)$. In the 4D Einstein frame, the warped product metric ansatz takes the form
\begin{equation}\label{eq:metric_ansatz}
ds_{5}^{2} = g_{MN}^{(5)} dx^{M} dx^{N} = e^{-2\alpha \varphi(x)} g_{\mu \nu}^{(E)}(x) dx^{\mu} dx^{\nu} + e^{4\alpha \varphi(x)} dy^{2} \, ,
\end{equation}
where $M,N \in \{0,1,2,3,5\}$ and $g_{\mu\nu}^{(E)}$ denotes the 4D Einstein-frame metric. The exponents $-2\alpha$ and $4\alpha$ are chosen specifically to eliminate non-minimal couplings between the radion $\varphi$ and the 4D Ricci scalar $\mathcal{R}^{(E)}$. The physical circumference of the compact extra dimension is modulated by the radion as
\begin{equation}\label{eq:circumference}
L(\varphi) = \int_{0}^{2\pi R_0} \sqrt{g_{55}^{(5)}}\,dy = 2\pi R_{0} e^{2\alpha \varphi(x)} \, ,
\end{equation}
with $\varphi(x) > 0$.

In general, any 5D metric fluctuation along the compact circle $S^1$ can be expanded in a KK Fourier series:
\begin{equation}
\varphi(x,y) = \varphi_{0}(x) + \sum_{n \neq 0} \varphi_{n}(x) e^{i n y / R_0} \, .
\end{equation}
To obtain a low-energy 4D effective EFT, we retain only the massless zero mode $\varphi_{0}(x) \equiv \varphi(x)$, which is uniform along the extra dimension $y$. As shown in Sec.~\ref{sec:6}, the $n \neq 0$ scalar modes are pure gauge degrees of freedom absorbed by massive spin-2 KK gravitons of mass.

The 5D gravitational dynamics are governed by the 5D Einstein--Hilbert action,
\begin{equation}\label{eq:EH_5D}
S_{\text{EH}} = \frac{M_{5}^{3}}{2} \int d^{4}x \, dy \, \sqrt{-g^{(5)}} \, \mathcal{R}^{(5)} \, ,
\end{equation}
where $M_5$ is the fundamental 5D reduced Planck mass. Evaluating the 5D metric determinant and Ricci scalar for the metric ansatz~\eqref{eq:metric_ansatz} (see Appendix~\ref{app:derivation} for the full step-by-step calculation) yields
\begin{equation}
  \sqrt{-g^{(5)}} = e^{-2\alpha\varphi} \sqrt{-g^{(E)}}  \label{eq:det_main}
\end{equation}
and
\begin{equation}
\mathcal{R}^{(5)} = e^{2\alpha\varphi} \left[ \mathcal{R}^{(E)} - 6\alpha^{2} g_{(E)}^{\mu\nu} \partial_{\mu}\varphi \, \partial_{\nu}\varphi + 2\alpha \, \Box_{E}\varphi \right] \, . \label{eq:ricci_main}
\end{equation}
The conformal factors cancel. Integrating over the circle and dropping the total divergence gives
\begin{equation}S_{\rm EH}=\frac{2\pi R_0M_5^3}{2}\int d^4x\sqrt{-g^{(E)}}[\mathcal{R}^{(E)}-6\alpha^2(\partial\varphi)^2].\end{equation}
Canonical normalization requires
\begin{equation}
  M_5={M_p^{2/3}\over(2\pi R_0)^{1/3}},\qquad \alpha=\frac1{\sqrt6M_p}.\end{equation}
  For the radion dependent 5D Planck mass one then gets
  \begin{eqnarray}\label{m5phi}
 M_5(\phi)=M_5\exp\!\left(-\frac{\varphi}{\sqrt{6}\,M_p}\right)\, .
 \end{eqnarray}

Including a bulk cosmological constant, flux stabilization or Casimir energy gives
\begin{equation}\label{tempone}S_{4D}=\int d^4x\sqrt{-g^{(E)}}\left[\frac{M_p^2}{2}R^{(E)}-\frac12(\partial\varphi)^2-V_{\rm eff}(\varphi)\right] \,,\end{equation}
where $V_{\rm eff}(\varphi)$ denotes the radion-sector potential before adding PBH matter.

\section{Localized 5D Primordial Black Hole Coupling}
\label{sec:3}

Consider a localized 5D PBH, whose horizon radius satisfies $r_{s} \ll L(\varphi)$. In the 5D bulk frame, its intrinsic Arnowitt--Deser--Misner (ADM) mass $M_{0}$ is fixed entirely by 5D geometry and the fundamental scale $M_{5}$, so its point-particle worldline action is
\begin{equation}\label{eq:S_PBH_5D}
S_{\text{PBH}} = -M_{0} \int d\tau_{5} = -M_{0} \int \sqrt{-g_{MN}^{(5)} \frac{dx^{M}}{d\lambda} \frac{dx^{N}}{d\lambda}}\, d\lambda \, .
\end{equation}
For a PBH moving slowly in the compact extra dimension ($dy/d\lambda \simeq 0$), we substitute the 4D Einstein-frame metric relation $g_{\mu\nu}^{(5)} = e^{-2\alpha\varphi(x)} g_{\mu\nu}^{(E)}$ into~\eqref{eq:S_PBH_5D}:
\begin{equation}\label{eq:S_PBH_4D}
S_{\text{PBH}} = -M_{0} \int e^{-\alpha \varphi(x)} \sqrt{-g_{\mu\nu}^{(E)} \frac{dx^{\mu}}{d\lambda} \frac{dx^{\nu}}{d\lambda}}\, d\lambda = -\int M_{\text{PBH}}(\varphi) \, d\tau_{E} \, ,
\end{equation}
where $d\tau_{E} = \sqrt{-g_{\mu\nu}^{(E)} dx^{\mu} dx^{\nu}}$ is the proper time element measured by a 4D Einstein-frame observer. Reading off the effective 4D Einstein-frame mass $M_{\text{PBH}}(\varphi)$ and using $\alpha = 1/(\sqrt{6}\,M_p)$ yields the exact exponential coupling to the radion $\varphi$:
\begin{equation}\label{eq:pbh_mass_radion}
  M_{\text{PBH}}(\varphi) = M_{0} \exp\!\left(-\frac{\varphi}{\sqrt{6}\,M_p}\right) \, .
\end{equation}
A point worth noting at this juncture is that at fixed black hole entropy ${\cal S}_{\rm BH}$ the 5D Schwarzschild relations~\cite{Anchordoqui:2001cg} 
\begin{equation}
M_0=3\pi^2M_5^3r_s^2,\quad {\cal S}_{\rm BH}=4\pi^3M_5^3r_s^3,\quad M_0=\frac{3}{4^{2/3}}M_5 {\cal S}_{\rm BH}^{2/3} 
\end{equation}
independently justify constant intrinsic mass. Finite compactification effects generically correct the leading mass and charge at order $(r_s/R)^2$ in five dimensions. 

For the radion dependent black hole radius one obtains the following expression:
\begin{eqnarray}
  r_{\rm PBH}(\phi)=r_s \exp\!\left(\frac{\varphi}{\sqrt{6}\,M_p}\right)\, .
 \end{eqnarray}
Using Eq.~(\ref{m5phi}) one see that the black hole entropy does not depend on $\varphi$, i.e. ${\cal S}_{ BH}(\phi)={\cal S}_{BH,0}$ (see Appendix~\ref{app:b} for a summary of all scaling relations).
Therefore in our fading dark matter scenario, the five-dimensional black hole entropy stays constant, provided that the evolution is adiabatic, which means that Hawking evaporation and accretion are negligible.

In coupled quintessence and scalar-tensor theories, the dimensionless positive fading coupling $\beta_{0}$ between a scalar field $\varphi$ and a matter species of mass $M(\varphi)$ is defined as~\cite{Anchordoqui:2026hys}
    \begin{equation}\label{eq:beta0_def}
    \beta_{0} \equiv - M_p \frac{d \ln M_{\text{PBH}}(\varphi)}{d\varphi} = \frac{1}{\sqrt{6}} \, .
    \end{equation}
The value $\beta_{0} = 1/\sqrt{6}$ is independent of the black hole mass $M_{0}$, the coordinate radius $R_{0}$, and the 5D Planck scale $M_{5}$; it is fixed entirely by the $5 \to 4$ dimensional reduction. Between two localized 5D PBHs, exchanging light radions mediates a long-range attractive scalar fifth force in addition to Newtonian gravity, with relative strength~\cite{Bedroya:2025fwh} \begin{equation}
\label{eq:fifth_force_ratio}
    \frac{F_{\varphi}}{F_{\text{grav}}} = 2\beta_{0}^{2} = \frac{1}{3} \, .
    \end{equation}
Because an unscreened dark-sector fifth force of strength $1/3$ exceeds cosmological and structure-formation bounds ($c' \lesssim 0.2$~\cite{Kesden:2006zb}), phenomenological viability requires either stabilizing the radion or rotating the rolling quintessence trajectory across multiple moduli. It is this that we now turn to study.

\section{Multi-Moduli Mixing and Two-Field Effective Lagrangian}\label{sec:4}

In the dark dimension, the 5D radion $\varphi$ sets the extra dimension's physical circumference $L(\varphi) = 2\pi R_{0} \exp(\sqrt{2/3}\,\varphi / M_p)$ and fixes the bare 5D PBH mass coupling to $\beta_{0} = 1/\sqrt{6}$. To obtain a suppressed dark-matter coupling $c' \simeq 0.05$ without violating the Swampland de Sitter slope bound $c = \vert\nabla V\vert/V \sim \mathcal{O}(1)$~\cite{Obied:2018sgi}, we introduce a second light scalar modulus $\chi$ (such as an internal cycle volume, a dilaton, or a complex structure modulus) with a flat field-space metric.

Combining the 4D Einstein-frame gravitational and scalar sectors with a localized population of 5D PBHs yields the two-field Lagrangian
\begin{equation}\label{eq:two_field_lagrangian}
\mathscr{L}_{4\text{D}} = \sqrt{-g^{(E)}} \left[ \frac{M_p^{2}}{2}\mathcal{R}^{(E)} - \frac{1}{2}(\partial \varphi)^{2} - \frac{1}{2}(\partial \chi)^{2} - V(\varphi, \chi) \right] - \sum_{i \in \text{PBH}} M_{0} \ e^{-\varphi/(\sqrt{6}\,M_p)}\ \frac{d\tau_{i}}{dt} \ ,
\end{equation}
where $d\tau_{i} = \sqrt{-g_{\mu\nu}^{(E)} dx_{i}^{\mu} dx_{i}^{\nu}}$ is the Einstein-frame proper time interval along the $i$-th black hole worldline.

Next, we assume that the scalar potential $V(\varphi, \chi)$ is generated by flux stabilization or Casimir energies that depend on two linear combinations of $(\varphi, \chi)$
\begin{equation}\label{eq:two_field_potential}
V(\varphi, \chi) = V_0 \exp\!\left(-\frac{\lambda_{1}\varphi + \lambda_{2}\chi}{M_p}\right) + \frac{1}{2} m_{\perp}^{2} \left(\chi \cos\theta - \varphi \sin\theta\right)^{2} \, ,
\end{equation}
where the quadratic mass term creates a steep stabilizing valley (with heavy mass $m_{\perp} \gg H$) oriented at an angle $\theta$ in $(\varphi, \chi)$ field space, while the exponential term provides a gentle runaway slope along the valley floor.

We perform an orthogonal $SO(2)$ rotation by angle $\theta$ so that $\phi$ denotes the light quintessence mode rolling along the valley floor and $\psi_{\perp}$ denotes the heavy stabilized mode transverse to the valley:
\begin{equation}\label{eq:so2_rotation}
\begin{pmatrix} \varphi \\ \chi \end{pmatrix} = \begin{pmatrix} \cos\theta & -\sin\theta \\ \sin\theta & \cos\theta \end{pmatrix} \begin{pmatrix} \phi \\ \psi_{\perp} \end{pmatrix} \, ,
\end{equation}
or explicitly,
\begin{equation}\label{eq:field_rotation_explicit}
\varphi = \phi \cos\theta - \psi_{\perp} \sin\theta \, , \qquad \chi = \phi \sin\theta + \psi_{\perp} \cos\theta \, .
\end{equation}
Because the rotation is orthogonal, the kinetic terms remain canonically normalized and diagonal,
\begin{equation}\label{eq:kinetic_diag}
-\frac{1}{2}(\partial \varphi)^{2} - \frac{1}{2}(\partial \chi)^{2} = -\frac{1}{2}(\partial \phi)^{2} - \frac{1}{2}(\partial \psi_{\perp})^{2} \, ,
\end{equation}
while the quadratic valley combination simplifies directly to $\chi \cos\theta - \varphi \sin\theta = \psi_{\perp}$. For $m_{\perp} \gg H_{0}$, the heavy field $\psi_{\perp}$ is frozen at the valley minimum $\psi_{\perp} \simeq 0$. Integrating out $\psi_{\perp}$ ($\psi_{\perp} = 0$) leaves a single-field effective theory for the light quintessence field $\phi$:
\begin{equation}\label{eq:eff_lagrangian}
  \mathscr{L}_{\text{eff}} = \sqrt{-g^{(E)}} \left[ \frac{M_p^{2}}{2}\mathcal{R}^{(E)} - \frac{1}{2}(\partial \phi)^{2} - V(\phi)
\right] - \sum_{i \in \text{PBH}} M_{0} e^{-c'\phi / M_p} \frac{d\tau_{i}}{dt} \, ,
\end{equation}
where $V(\phi) = V_{0} e^{-c\phi / M_p}$.

Reading off the effective exponential parameters in Eq.~\eqref{eq:eff_lagrangian} in terms of the field-space rotation angle $\theta$ gives the dark matter coupling ($c'$) and the dark energy potential slope ($c$). Specifically, projecting the universal 5D radion coupling $\beta_{0} = 1/\sqrt{6}$ onto the rolling trajectory $\varphi = \phi \cos\theta$ multiplies the coupling by $\cos\theta$:
    \begin{equation}\label{eq:beta_eff}
    c' = \beta_0\cos\theta=\frac{\cos\theta}{\sqrt{6}} \simeq 0.05 \quad \implies \quad \cos\theta \approx 0.1225 \quad (\theta \approx 83.0^{\circ}) \, .
    \end{equation}
Substituting $\varphi = \phi \cos\theta$ and $\chi = \phi \sin\theta$ into the exponential potential yields the effective slope
    \begin{equation}\label{eq:slope_c}
    c = \lambda_{1} \cos\theta + \lambda_{2} \sin\theta \approx 0.1225\,\lambda_{1} + 0.9925\,\lambda_{2} \, .
    \end{equation}
With natural $\mathcal{O}(1)$ microscopic exponents such as $\lambda_{1} \sim 1$ and $\lambda_{2} \sim -1$, the rotated trajectory yields $c \sim -0.87$ — matching both the Swampland de Sitter expectation and the DESI DR2 + SN observational preference~\cite{Bedroya:2025fwh,Obied:2026flz}, while simultaneously suppressing the PBH fifth-force coupling to $c' \simeq 0.05$ (safely below the $c' \lesssim 0.2$ observational bound). As emphasized in~\cite{Vafa:2026ccm}, a quintessence trajectory near an interior moduli-space ridge or saddle point naturally rolls predominantly orthogonal to the radial volume modulus, realizing $c' \sim 0.05$ alongside $|c| \sim \mathcal{O}(1)$.

In addition, since $c_\perp=-\lambda_1\sin\theta+\lambda_2\cos\theta$, the heavy field is displaced by the potential and matter source
\begin{equation}
  \psi_{\perp,\min}\simeq\frac{c_\perp V-\beta_0\sin\theta\,\rho_{\rm DM}}{m_\perp^2 M_p} \, .
\end{equation}  
The displacement is of order $M_p H^2/m_\perp^2$ for order-one slopes and cosmological densities. Alongside the adiabaticity condition $m_\perp \gg H$ across the relevant epochs, we require the potential minimum to vary slowly.

Because the rolling quintessence field $\phi(t)$ drives a simultaneous cosmological drift in the radion $\varphi(t) = \phi(t)\cos\theta$, the physical size of the dark dimension evolves dynamically in the black hole picture. Combining Eq.~\eqref{eq:circumference} with Eq.~\eqref{eq:pbh_mass_radion} reveals an exact inverse-square scaling between the extra-dimensional radius $R(\varphi)$ and the 4D Einstein-frame PBH mass:
\begin{equation}\label{eq:radius_pbh_relation}
R(\varphi) = R_{0} \exp\!\left(\frac{2\varphi}{\sqrt{6}\,M_p}\right) = R_{0} \left[\frac{M_{0}}{M_{\text{PBH}}(\varphi)}\right]^{2} \, .
\end{equation}
Consequently, the direction of the radion drift determines the co-evolution of the extra dimension and the PBH mass:
\begin{itemize}[noitemsep,topsep=0pt]
    \item {\it Expanding dark dimension ($\Delta\varphi > 0$):} As the extra dimension expands ($R(\varphi)$ increases), the 4D Einstein-frame mass $M_{\text{PBH}}(\varphi)$ decreases exponentially over cosmic time. This corresponds directly to the \emph{fading dark matter} regime favored by DESI~\cite{Bedroya:2025fwh,Obied:2026flz}, in which dark matter energy density dilutes faster than $a^{-3}$.
    \item {\it Contracting dark Dimension ($\Delta\varphi < 0$):} Conversely, if $\varphi$ drifts toward larger positive values, the extra dimension contracts ($R(\varphi)$ decreases) while the effective 4D PBH mass grows.
    \item {\it Near-horizon warping vs.\ cosmological drift:} Locally within $r \lesssim R(\varphi)$, a small 5D PBH ($r_{s} \ll R(\varphi)$) warps the compact space around its horizon. However, at cosmological distances $r \gg R(\varphi)$, massive KK gravitons are Yukawa-suppressed and the extra dimension settles smoothly to its homogeneous, time-evolving radius $R(\varphi(t))$.
\end{itemize}

\section{Black Hole Mass Coupling at Constant Internal Volume}
\label{sec:5}

In higher-dimensional realizations of the dark dimension, such as $D = 10$ superstring compactifications, the internal geometry consists of one mesoscopic spatial circle of circumference $L_{\mathrm{large}}$ and an $n$-dimensional compact internal manifold $\mathcal{M}_{n}$ (with $n = D - 5$, so $n = 5$ in ten dimensions) of characteristic radius $R_{\mathrm{small}}$ and volume ${\cal V}_{\mathrm{small}} \sim R_{\mathrm{small}}^{n}$.\footnote{The dark dimension can also be realized as an $S^1/\mathbb{Z}_2$ interval bounded by end-of-the-world 9-branes (EW9-branes)~\cite{Schwarz:2024tet,Blumenhagen:2026rgu}, arising from the strong-coupling limit of 10D $E_8 \times E_8$ heterotic string theory, a non-perturbative eleventh dimension invisible in string perturbation theory. Gravity propagates across the $\mathbb{R}^{10} \times S^1/\mathbb{Z}_2$ bulk, while the $E_8 \times E_8$ gauge fields are confined to the $\mathbb{Z}_{2}$ fixed planes at the two EW9-branes. In 11D supergravity (M-theory) units, the 10D $E_8$ coupling is fixed; upon compactifying six spatial dimensions on a Calabi–Yau (CY6) manifold, the 4D tree-level couplings are governed by the CY6 volume in $M_{11}$ units~\cite{Witten:1996mz,Banks:1996ss}. Observed ${\cal O}(1)$ Standard Model gauge couplings therefore require a volume $\sim {\cal O}(1)$ in $M_{11}$ units on the visible brane. A generalization of our PBH fading dark sector to EW9-branes on an interval should be straightforward.} A natural dynamical question is whether a PBH  still acquires a non-zero coupling to the rolling quintessence field $\phi$ if the internal moduli evolve along a trajectory that keeps the total $D$-dimensional compactification volume constant
\begin{equation}
\mathcal{V}_{\mathrm{total}}(\phi) \equiv L_{\mathrm{large}}(\phi)\,{\cal V}_{\mathrm{small}}(\phi) = \mathrm{constant} \, .
\label{eq:const_vol_condition}
\end{equation}
In this section, we demonstrate that when the PBH horizon radius $r_{s}$ sits in the intermediate hierarchy
\begin{equation}
R_{\mathrm{small}} \ll r_{s} \ll R_{\mathrm{large}} \, ,
\label{eq:intermediate_hierarchy}
\end{equation}
the answer is affirmative: the 4D Einstein-frame PBH mass $M_{\mathrm{PBH}}(\phi)$ continues to evolve dynamically along the constant-volume trajectory.

\subsection{Scale Separation and Effective Dimensionality}

Consider a PBH whose Schwarzschild radius $r_{s}$ sits strictly in the intermediate hierarchy of (\ref{eq:intermediate_hierarchy}), with $R_{\mathrm{large}} \sim \mathcal{O}(\mu\mathrm{m})$ the radius of the dark dimension and $R_{\mathrm{small}}$ the characteristic length scale of the small $n$-dimensional internal manifold $\mathcal{M}_{n}$ (whose volume is stabilized by a distinct canonically normalized breathing modulus $\sigma$). Because $r_{s} \gg R_{\mathrm{small}}$, the black hole horizon cannot resolve structure along $\mathcal{M}_{n}$; it wraps the small internal manifold uniformly with horizon topology $S^{3} \times \mathcal{M}_{n}$. Conversely, because $r_{s} \ll R_{\mathrm{large}}$, the black hole is localized as a point-like object inside the 5D bulk of the dark dimension. Its intrinsic 5D ADM mass is therefore controlled by the effective 5D reduced Planck mass $M_{5}(\phi)$ rather than the fundamental $D$-dimensional Planck scale $M_{D}$.

Relating the fundamental $D$-dimensional reduced Planck mass $M_{D}$ to the effective 5D and 4D reduced Planck scales ($M_{5}$ and $M_{p}$, respectively) clarifies why fixing $\mathcal{V}_{\mathrm{total}}$ does not decouple the black hole from the quintessence field $\phi$. Dimensional reduction from $D = 5 + n$ to $4$ dimensions yields
\begin{equation}
M_{p}^{2} = M_{D}^{3+n}\, L_{\mathrm{large}}(\phi)\, {\cal V}_{\mathrm{small}}(\phi) = M_{D}^{3+n}\, \mathcal{V}_{\mathrm{total}} = \mathrm{constant} \, .
\label{eq:mp_const}
\end{equation}
Along the constant-volume trajectory \eqref{eq:const_vol_condition}, the 4D reduced Planck mass $M_{p}$ is strictly constant even prior to any 4D Weyl rescaling. However, the effective 5D Planck scale $M_{5}(\phi)$ is determined solely by the volume of the small internal manifold $\mathcal{M}_{n}$
\begin{equation}
M_{5}^{3}(\phi) = M_{D}^{3+n}\, {\cal V}_{\mathrm{small}}(\phi) = \frac{M_{p}^{2}}{L_{\mathrm{large}}(\phi)} \, .
\label{eq:m5_varying}
\end{equation}
As the dark dimension expands ($L_{\mathrm{large}}(\phi)$ increases) and the small internal manifold contracts (${\cal V}_{\mathrm{small}}(\phi)$ decreases) to hold $\mathcal{V}_{\mathrm{total}}$ fixed, $M_{5}(\phi)$ decreases as $L_{\mathrm{large}}(\phi)^{-1/3}$. Because a localized 5D Schwarzschild black hole of fixed horizon entropy has an ADM mass proportional to $M_{5}(\phi)$~\cite{Anchordoqui:2001cg}, its 4D Einstein-frame mass decreases monotonically as the dark dimension expands.

\subsection{Black Hole Mass Coupling Along a Constant-Volume Trajectory}

To compute the coupling strength $\beta_{\mathrm{cv}}$, which now replaces $\beta_0$, self-consistently, we parameterize the $D = (5 + n)$-dimensional metric in the four-dimensional Einstein frame as
\begin{equation}\label{eq:d_dim_metric}
ds_{5+n}^{2} = e^{2A}\, g_{\mu\nu}^{(E)} dx^{\mu} dx^{\nu} + e^{2B}\, dy^{2} + e^{2C}\, \hat{g}_{ab} dz^{a} dz^{b} \, ,
\end{equation}
where $y \in [0, 2\pi R_{0})$ parametrizes $S^{1}$ with $L_{\mathrm{large}} = 2\pi R_{0} e^{B}$, and $\hat{g}_{ab}$ is the unit-volume metric on $\mathcal{M}_{n}$ with fiducial volume $v_{0}$ so that ${\cal V}_{\mathrm{small}} = v_{0} e^{nC}$. Integrating the $D$-dimensional Einstein--Hilbert action over $S^{1} \times \mathcal{M}_{n}$
\begin{equation}
S_{\text{EH}}=\frac{M_{D}^{3+n}}{2}\int d^{4}x\,dy\,d^{n}z\,\sqrt{-g^{(5+n)}}\mathcal{R}^{(5+n)}\supset \frac{M_{p}^{2}}{2}\int d^{4}x\,\sqrt{-g^{(E)}}\,e^{2A+B+nC}\mathcal{R}^{(E)}
\end{equation}
while keeping $M_{p}^{2} = M_{D}^{3+n}(2\pi R_{0} v_{0})$ constant in the 4D Einstein frame requires
\begin{equation}\label{eq:4d_einstein_cond}
  2A + B + nC = 0 \,,
\end{equation}
implying $A = -(B + nC)/2$.\footnote{
For the block-diagonal $(5+n)$-dimensional warped product metric \eqref{eq:d_dim_metric}, the determinant factorizes across the three subspaces: the non-compact four-dimensional spacetime, the single mesoscopic dark dimension, and the $n$-dimensional compact internal manifold. Consequently, the volume element $\sqrt{-g^{(5+n)}}$ receives the following distinct contributions:
 {\it (i)}~the 4D block, $\sqrt{\det(e^{2A} g_{\mu\nu}^{(E)})} = e^{4A}\sqrt{-g^{(E)}}$; {\it (ii)}~the dark dimension,  $\sqrt{e^{2B}} = e^{B}$; {\it (iii)}~the small internal manifold of $n$ dimensions, $\sqrt{\det(e^{2C} \hat{g}_{ab})} = \left(e^{2C}\right)^{n/2} \sqrt{\hat{g}} = e^{nC}\sqrt{\hat{g}}$. In addition, raising the 4D indices with $g_{(5+n)}^{\mu\nu} = e^{-2A} g_{(E)}^{\mu\nu}$ scales the 4D curvature piece by $e^{-2A}$ and so the Ricci scalar contributes
$\mathcal{R}^{(5+n)}=e^{-2A}\mathcal{R}^{(E)}+\cdots$, where the ellipsis denotes kinetic terms for the moduli fields $A$, $B$, and $C$, as well as curvature contributions from the internal spaces. Combining the volume element with the Ricci scalar expansion inside the Einstein--Hilbert integrand yields $\sqrt{-g^{(5+n)}}\,\mathcal{R}^{(5+n)}=\left(e^{4A+B+nC}\right)\left(e^{-2A}\mathcal{R}^{(E)}+\cdots \right)\sqrt{-g^{(E)}}\sqrt{\hat{g}}=e^{2A+B+nC}\sqrt{-g^{(E)}}\sqrt{\hat{g}}\,\mathcal{R}^{(E)}+\cdots$.} Note that $A = 0$ holds specifically on the constant-volume slice $B + nC = 0$, whereas in the intermediate five-dimensional reduction (before imposing $B + nC = 0$) the conformal factor $A$ is non-zero and generates kinetic mixing between $B$ and $C$.

Substituting Eq.~\eqref{eq:4d_einstein_cond} into the Einstein--Hilbert action gives the scalar kinetic Lagrangian (with the Einstein-frame volume element understood)
\begin{eqnarray}
\mathscr{L}_{\rm kin} & = & -\frac{M_p^2}{2}\left[(\partial B)^2+n(\partial C)^2+\frac12(\partial B+n\partial C)^2\right]\notag\\
&= &-\frac{M_p^2}{4}\left[3(\partial B)^2+n(n+2)(\partial C)^2+2n\partial B\partial C\right].
\end{eqnarray}
Enforcing constant volume sets $C=-B/n$ for $n\geq1$, so that
\begin{equation}
  \mathscr{L}_{\rm kin}=-\frac{(n+1)M_p^2}{2n}(\partial B)^2.
  \label{eq:kin_const_vol}
\end{equation}
Matching Eq.~\eqref{eq:kin_const_vol} to the canonically normalized rolling quintessence kinetic term $-\frac{1}{2}(\partial\phi)^{2}$ fixes the exponents $B$ and $C$ along the constant-volume trajectory (choosing the expanding dark dimension branch with $\phi>0$ and $\Delta\phi>0$) gives
\begin{equation}
B(\phi)=+\sqrt{\frac{n}{n+1}}\frac{\phi}{M_p},\qquad C(\phi)=-\frac{1}{\sqrt{n(n+1)}}\frac{\phi}{M_p}.
\end{equation}
The canonically normalized radion and breathing modulus in the sequential reduction are
\begin{equation}
\varphi=+\sqrt{\frac32}M_p(B+nC/3),\qquad
\sigma=M_p\sqrt{\frac{n(n+3)}3}\,C.
\end{equation}
Their kinetic terms are diagonal and canonical. Along the constant-volume trajectory,
\begin{equation}
\varphi=\sqrt{\frac{2n}{3(n+1)}}\,\phi,\qquad
\sigma=-\sqrt{\frac{n+3}{3(n+1)}}\,\phi.
\end{equation}
The squared projection coefficients sum to unity, as required by canonical normalization.

To read off the mass of the localized five-dimensional PBH ($R_{\rm small}\ll r_s\ll R_{\rm large}$), we reduce Eq.~(\ref{eq:d_dim_metric}) first from $D=5+n$ to the 5D Einstein frame
\begin{equation}
ds_{5,E}^2=g_{MN}^{(5,E)}dx^Mdx^N\end{equation}
by absorbing the $\mathcal M_n$ volume factor $e^{nC}$:
\begin{equation}
  ds_{5,E}^2=e^{2nC/3}\left(e^{2A}g_{\mu\nu}^{(E)}dx^\mu dx^\nu+e^{2B}dy^2\right).
\end{equation}
Evaluating along the constant-volume slice $A=0$ and $nC=-B$ gives
\begin{equation}
  g_{\mu\nu}^{(5,E)}=e^{2nC/3}g_{\mu\nu}^{(E)}=e^{-2B/3}g_{\mu\nu}^{(E)}.
\end{equation}
Substituting this metric into the 5D PBH worldline action
\begin{equation}
  S_{\rm PBH}=-M_0\int\sqrt{-g_{\mu\nu}^{(5,E)}dx^\mu dx^\nu}\end{equation}
yields the effective four-dimensional Einstein-frame mass
\begin{equation}
  M_{\rm PBH}(\phi)=M_0e^{nC/3}=M_0\exp\left(-\frac13\sqrt{\frac{n}{n+1}}\frac{\phi}{M_p}\right).\end{equation}
Reading off the dimensionless fifth-force coupling
\begin{equation}
  \label{betacv}
  \beta_{\rm cv}\equiv -M_p\frac{d\ln M_{\rm PBH}}{d\phi}\end{equation}
gives
\begin{equation}
\beta_{\rm cv}=\frac13\sqrt{\frac{n}{n+1}}.\end{equation}
For $n=5$ small internal dimensions, this evaluates to
\begin{equation}
  \beta_{\rm cv}|_{n=5}=\frac13\sqrt{\frac56}\simeq0.3043,\end{equation}
whereas for a single shrinking internal dimension ($n=1$),
\begin{equation}
  \beta_{\rm cv}|_{n=1}=\frac1{\sqrt{18}}\simeq0.236.\end{equation}
As the dark dimension expands ($\Delta\phi>0$, $\Delta B>0$), $M_{\rm PBH}(\phi)$ decreases even though ${\cal V}_{\rm total}$ is constant. Mixing with an additional modulus $\chi$ as in Sec.~\ref{sec:4} can suppress the effective coupling to $c'\simeq0.05$.

\begin{figure}
  \postscript{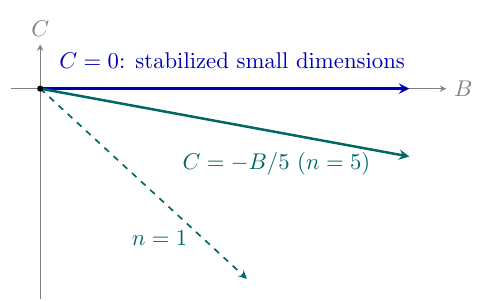}{0.9}
\caption{Schematic trajectories for increasing $B$ (positive rolling of $\phi$). The constant-volume paths compensate expansion by contraction of the small dimensions. \label{fig:1}}
\end{figure}

 More generally, consider a straight trajectory $C=\kappa B$ (up to constant offsets). The Einstein-frame mass is $M_{\rm PBH}=M_0\exp(-B/2-nC/6)$, and Eq.~(31) gives
 \begin{equation}
B=+\sqrt{\frac{2}{3+2n\kappa+n(n+2)\kappa^2}}\frac{\phi}{M_p}.\end{equation}
The interpolating coupling is therefore
\begin{equation}
\beta_{n,\kappa}=\frac{1+n\kappa/3}{\sqrt{2[3+2n\kappa+n(n+2)\kappa^2]}}.
  \label{betankappa}
\end{equation}
The mass is $M_0e^{-\beta_{n,\kappa}\phi/M_p}$. For the two trajectories shown in Fig.~\ref{fig:1}, $\beta>0$ and $\Delta\phi>0$ imply fading PBHs and expansion of the large dimension. For $\kappa=0$ (stabilized small dimensions), (\ref{betankappa}) gives $\beta_0=1/\sqrt6$, independently of $n$. For $\kappa=-1/n$, it gives Eq.~(\ref{betacv}). The fading branch with $\Delta\phi>0$ requires $1+n\kappa/3>0$.

\begin{figure}
  \postscript{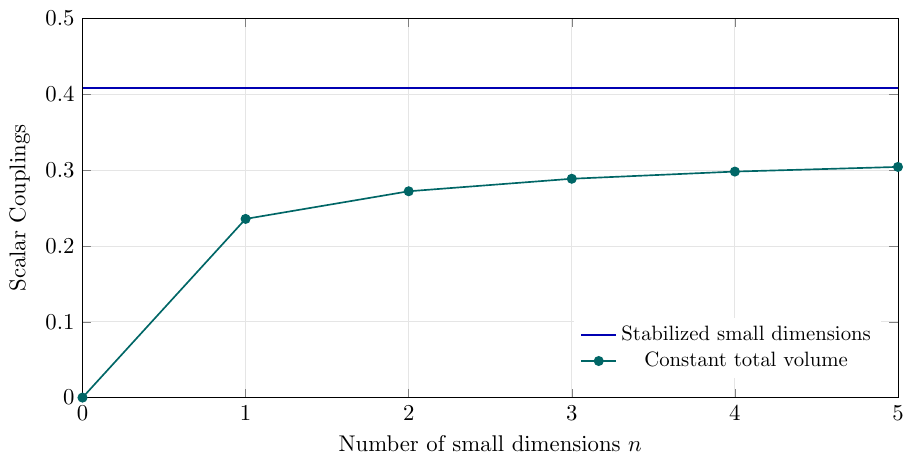}{0.9}
\caption{Coupling $\beta_{\rm cv}$ as functions of $n$. The open point at $n=0$ denotes a formal limit, not a propagating constant-volume modulus. Lines guide the eye between integer values. The horizontal line indicates $\beta_0$. \label{fig:2}}
\end{figure}

It is important to emphasize that the formal limit $n\to0$ of the constant-volume coupling does not reproduce the pure five-dimensional radion coupling $\beta_0=1/\sqrt6$. The reason is that the constant-volume constraint $B+nC=0$ becomes degenerate in this limit. In the absence of additional internal dimensions, there is no compensating breathing mode, and the constraint freezes the radius of the dark dimension. Consequently, the fluctuation of $B$ at fixed canonical field excursion vanishes and the PBH scalar coupling tends to zero. To recover the pure five-dimensional result, one must instead stabilize the small internal dimensions while allowing the total compactification volume to vary. These two limits, which correspond to physically distinct trajectories in moduli space, are encapsulated in Fig.~\ref{fig:2} and summarized in Table~\ref{tabla:1}.

\begin{table}
\caption{Key properties and scaling relations for the stabilized small-dimensions ($C=0$) and constant-volume ($C=-B/n$) trajectories. \label{tabla:1}}
\begin{tabular}{lcc}\hline \hline
Property & ~~~~~~~~~~Stabilized small dimensions~~~~~~~~~~ & ~~~~~~~~Constant volume~~~~~~~~\\\hline
Trajectory & $C=0$ & $C=-B/n$\\
Total volume & varies & fixed\\
Weyl factor $A$ & $-B/2$ & $0$\\
PBH mass scaling & $R^{-1/2}$ & $R^{-1/3}$\\
Coupling & $1/\sqrt6$ & $\sqrt{n/(n+1)}/3$\\
Formal $n\to0$ limit ~~~~~ & ~~~~~$0.40825$~~~~~ & $0$\\\hline \hline
\end{tabular}
\end{table}

In summary, a PBH smaller than all compact dimensions ($r_{s} \ll R_{\mathrm{small}}$) or larger than all compact dimensions ($r_{s} \gg R_{\mathrm{large}}$) couples solely to the fixed scales $M_{D}$ or $M_{p}$ and has $\beta = 0$ when ${\cal V}_{\rm total}$ is constant. In contrast, a 5D PBH in the intermediate window $R_{\mathrm{small}} \ll r_{s} \ll R_{\mathrm{large}}$ probes the contraction of $\mathcal{M}_{n}$ independently of the expansion of the dark dimension, automatically generating a non-zero coupling. Table~\ref{tab:const_vol_regimes} presents a classification of the different PBH regimes.

\begin{table}[h!]
\centering
\caption{Effective coupling $\beta_{\rm cv}$ of a primordial black hole to the rolling quintessence field $\phi$ along a constant-volume trajectory $L_{\mathrm{large}}(\phi)\, {\cal V}_{\mathrm{small}}(\phi) = \mathrm{constant}$ across different horizon scale regimes. \label{tab:const_vol_regimes}}
\vspace{0.2cm}
\begin{tabular}{@{}cccc@{}}
\hline \hline
  PBH Regime & Horizon Scale & Relevant Planck Scale~ &~~~Constant-Volume Coupling \\
  \hline
4D   & $r_{s} \gg R_{\mathrm{large}}$ & $M_{p}$ (fixed) & $\beta_{\rm cv} = 0$ (mass constant) \\
5D  & ~~~$R_{\mathrm{small}} \ll r_{s} \ll R_{\mathrm{large}}$~~~ & $M_{5}(\phi) \propto e^{-\beta\phi/M_p}$ & $\beta_{\rm cv} =\sqrt{n/(n+1)}/3$ \\
$D$-dimensional & $r_{s} \ll R_{\mathrm{small}}$ & $M_{D}$ (fixed) & $\beta_{\rm cv} = 0$ (mass constant) \\ \hline \hline
\end{tabular}
\end{table}

We end with an observation that
satisfying the Cassini bound~\cite{Bertotti:2003rm} on the parameterized post-Newtonian space-curvature parameter \begin{equation}
  |\gamma - 1| = \frac{4\beta_{\rm SM}^2}{1+2\beta_{\rm SM}^2} \lesssim 2.3 \times 10^{-5} \, ,
\end{equation}
requires suppressing fifth-force interactions in the visible sector. To achieve this, we localize Standard Model (SM) matter within the full higher-dimensional geometry so that $A=0$ along the constant-volume path. This renders SM masses ($m_{\rm SM} \propto e^A$) independent of shape moduli and sets their geometric coupling to zero ($\beta_{\rm SM} = 0$), while leaving PBHs coupled with strength $\beta _{\rm cv}$. 

\section{KK Spectrum and Validity of the 4D Effective Theory}\label{sec:6}

In a pure 5D Einstein--Hilbert compactification on $S^1$, there is no physical tower of heavier spin-0 radion states. Expanding the 5D metric perturbations into Fourier modes gives a tensor, vector and scalar at each nonzero KK level. The vector and scalar shift under diffeomorphisms and are absorbed by the massive spin-2 field.
\begin{equation}
  \delta h_{\mu5}^{(n)}\propto\partial_\mu\xi_5^{(n)}+in\xi_\mu^{(n)}/R,\qquad \delta h_{55}^{(n)}\propto2in\xi_5^{(n)}/R.\end{equation}
The remaining massive spin-2 modes have five polarizations, with Einstein-frame masses
\begin{equation}
m_n=\frac{|n|}{R_0}e^{-3\alpha\varphi}=\frac{|n|}{R}e^{-\alpha\varphi},\qquad n\in\mathbb {Z}-\{0\}.\end{equation}
At the reference radius ($\varphi=0$), this reduces to $|n|/R$. The zero-mode radion is the unique scalar degree of freedom in the 5D gravitational sector. Truncating the KK tower at $m_{\text{KK}} \sim 1\,\text{eV}$ therefore amounts to integrating out the massive spin-2 KK gravitons  $h_{\mu\nu}^{(n)}$ (and any bulk matter KK excitations), rather than heavier spin-0 radions.

Whether these $n \neq 0$ KK gravitons can be consistently integrated out depends on how the characteristic energy scale $E$ (or inverse length scale $\lambda^{-1}$) of a physical process compares to $m_{\text{KK}} \sim 1\,\text{eV}$. During early cosmological epochs such as Big Bang nucleosynthesis ($T \sim \text{MeV} \gg 1\,\text{eV}$), thermal energies surpass $R^{-1}$ and populate the full 5D KK tower in the plasma, causing the 4D zero-mode truncation to break down globally. Near matter--radiation equality and CMB decoupling ($T_{\text{eq}} \sim 0.8\,\text{eV} \lesssim 1\,\text{eV}$), thermal KK graviton production peaks and then shuts off as the universe cools below $m_{\text{KK}}$. Throughout the entire post-equality era, down to late-time cosmology where quintessence rolls on gigaparsec scales ($H_{0} \sim 10^{-33}\,\text{eV} \ll 1\,\text{eV}$), the $n \neq 0$ KK modes are no longer thermally excited and so the 4D zero-mode EFT reliably governs the background Friedmann expansion, radion evolution, and linear growth of large-scale structure.

A local exception occurs in the immediate near-horizon zone of a sub-micron 5D primordial black hole with Schwarzschild radius $r_{s} \ll R$ ($r_{s}^{-1} \gg 1\,\text{eV}$), where the compact geometry is resolved at distances $r \lesssim R$. Here, the black hole locally excites the full KK tower, replacing the 4D $1/r$ gravitational potential with its 5D $1/r^{2}$ counterpart, and has a Hawking temperature $T_{\text{H}} \sim r_{s}^{-1} \gg m_{\text{KK}}$. Despite this local 5D behavior, the 4D Einstein-frame worldline action~\eqref{eq:S_PBH_4D} remains accurate for post-equality cosmology on wavelengths $\lambda \gg R \sim 0.2\,\mu\text{m}$. In the static or slow-motion limit, exchanging a massive KK graviton of mass $m_{n} = |n|/R$ generates a Yukawa-suppressed potential proportional to $e^{-|n|r/R}/r$, so all $n \neq 0$ modes decay exponentially and decouple at separations $r \gg R$. In the language of matched asymptotic expansions, integrating out the short-distance 5D gravitational field inside a worldtube of radius $r_{\text{match}} \sim R \ll \lambda$ replaces the 5D Schwarzschild geometry with an effective 4D point particle characterized solely by its 4D Einstein-frame ADM mass $M_{\text{PBH}}(\varphi)$. Moreover, because 5D black holes with masses well above the present-day evaporation threshold ($M_{\text{PBH}} \gg 10^{10.5}\,\text{g}$, e.g., $M_{\text{PBH}} \gtrsim 10^{12}\,\text{g}$) have evaporation lifetimes vastly exceeding the age of the universe, their mass loss over $13.8\,\text{Gyr}$ is negligible. Consequently, post-equality cosmology is consistently described by the propagation of the massless 4D graviton $g_{\mu\nu}^{E}$ and zero-mode scalar $\phi$ over cosmological wavelengths $\lambda \gg R$, with long-lived 5D PBHs acting purely as stable, pressureless dark matter in the 4D EFT (and Hawking emission into the KK tower only needing to be included as an effective fluid source term if one considers much lighter, actively evaporating populations).

Finally, we emphasize that viable primordial black holes in the dark dimension are genuinely five-dimensional objects ($r_{s} \ll R$), as quantum gravity and swampland consistency constraints preclude the cosmological formation of macroscopic 4D black holes while permitting sub-micron 5D PBHs via mechanisms such as collapsing cosmic string loops or early phase transitions~\cite{Anchordoqui:2025opy}. Moreover, for a low reheating temperature near the cosmological lower bound, $T_i \simeq 6~\text{MeV}$ (compatible with $R \lesssim 0.2\,\mu\text{m}$ and $m_{\text{KK}} \gtrsim 1\,\text{eV}$; see Fig.~1 of~\cite{Langhoff:2026wiz}), UV freeze-in production of the KK graviton tower is strongly suppressed. Summing the per-mode freeze-in yield ($Y_{n} \sim T_{i}/M_{p}$) over the $N_{\text{modes}} \sim T_{i}/m_{\text{KK}}$ thermally accessible levels gives a present-day KK relic fraction~\cite{Langhoff:2026wiz,Langhoff:2026qqg}
\begin{equation}
\frac{\rho_{\text{KK}}}{\rho_{\text{DM}}} \sim 10^{-8} \left(\frac{T_i}{6\,\text{MeV}}\right)^{3} \left(\frac{m_{\text{KK}}}{1\,\text{eV}}\right)^{-1} \, .
\end{equation}
Consequently, thermally produced KK gravitons contribute a negligible fraction of the dark sector, leaving long-lived 5D PBHs as the dominant dark matter component.

\section{Conclusions}
\label{sec:7}

The dark dimension scenario offers a unified quantum-gravity framework that links the observed smallness of dark energy to the geometry of a mesoscopic extra spatial dimension. When combined with the swampland de Sitter conjecture, the cosmological drift of the radion modulus dynamically expands the extra dimension, driving an exponential dark matter–dark energy coupling that exponentially depletes the dark matter sector. This fading dark sector mechanism reproduces the apparent phantom crossing favored by recent DESI measurements without introducing pathological instabilities, while simultaneously relaxing cosmological bounds on the sum of neutrino masses.

In this paper, we have shown that PBHs  residing within the fifth-dimensional bulk provide a robust and minimally constrained realization of this coupled dark sector. Unlike dark matter scenarios dominated by spin-2 KK  gravitons, which are subject to tight late-time bounds from radiative decays and structure-disrupting kick velocities, and which require preserving a rapid $m_n(t) \propto t^{-2/7}$ intra-tower cascade, PBH dark matter couples directly to the rolling radion through its four-dimensional Einstein-frame mass scaling,
\begin{equation}
  m_{\text{PBH}}(\phi) \propto \exp(-c'\phi/M_p) \,,
\end{equation}
with $m_{\rm PBH} = \sum_i M_{{\rm PBH},i}$. 

By considering a low initial temperature of $T_i \sim 6~\text{MeV}$, thermal freeze-in of the bulk KK tower is sufficiently suppressed so that PBHs constitute the primary dark matter component. Consequently, the cosmological evolution of the dark sector becomes independent of intra-tower KK decay dynamics, eliminating the need for higher-derivative bulk operators or secondary cascades into quintessence modes. Taking a compactification scale of $R \sim 0.1~\mu\text{m}$, we demonstrated that this PBH-dominated fading dark sector satisfies all current laboratory, astrophysical, and cosmological constraints. Future precision measurements of late-time cosmic expansion and large-scale structure will further test the coupled radion dynamics, offering a promising observational window into the geometry of the dark dimension.

\acknowledgments{ We thank
  Lisa Randall, Marcos Riojas, and Cumrun Vafa for some valuable discussion. We also thank the Harvard Swampland Initiative for their warm hospitality and for providing a stimulating environment where the majority of this work was conceived and carried out. L.A.A. is supported by the U.S. National Science Foundation (NSF Grant PHY-2412679). D.L. is supported by the German-Israel-Project (DIP) on
  Holography and the Swampland. We used OpenAI’s ChatGPT-6 for computational cross-checks and independently verified all final equations.}

\appendix

\section{Explicit Derivation of the Volume Element and Ricci Scalar}\label{app:derivation}

In this appendix we provide the standard intermediate geometric calculations leading to~\eqref{eq:det_main} and~\eqref{eq:ricci_main} for the warped product metric~\eqref{eq:metric_ansatz}.

The metric components and inverses in the positive-radion convention are
\begin{equation}
g^{(5)}_{\mu\nu}=e^{-2\alpha\varphi}g^{(E)}_{\mu\nu},\quad g^{(5)}_{55}=e^{4\alpha\varphi},\quad g_{\mu5}=0,\end{equation}
\begin{equation}g_{(5)}^{\mu\nu}=e^{2\alpha\varphi}g_{(E)}^{\mu\nu},\quad g_{(5)}^{55}=e^{-4\alpha\varphi}.\end{equation}
Because the 5D metric is block-diagonal, its determinant factorizes into the 4D determinant and the $55$-component
\begin{equation}
  \det g^{(5)}=e^{-8\alpha\varphi}e^{4\alpha\varphi}\det g^{(E)}=e^{-4\alpha\varphi}\det g^{(E)}.\end{equation}
Taking the square root yields~\eqref{eq:det_main}
\begin{equation}
\sqrt{-g^{(5)}}=e^{-2\alpha\varphi}\sqrt{-g^{(E)}}.\end{equation}
Define $\tilde g=e^{-2\alpha\varphi}g^{(E)}$. The connection is
\begin{equation}
\Gamma^P_{MN}=\tfrac12g^{PQ}(\partial_Mg_{NQ}+\partial_Ng_{MQ}-\partial_Qg_{MN}).\end{equation}
\begin{align}\Gamma^\lambda_{\mu\nu}&=\tilde\Gamma^\lambda_{\mu\nu}, \\
\Gamma^5_{\mu5}&=2\alpha\partial_\mu\varphi, \\
  \Gamma^\lambda_{55}&=-2\alpha e^{4\alpha\varphi}\tilde g^{\lambda\sigma}\partial_\sigma\varphi.
\end{align}
The mixed components vanish. Using
\begin{equation}
{\cal R}_{MN}=\partial_P\Gamma^P_{MN}-\partial_N\Gamma^P_{MP}+\Gamma^P_{PQ}\Gamma^Q_{MN}-\Gamma^P_{NQ}\Gamma^Q_{MP},\end{equation}
we find
\begin{equation}{\cal R}^{(5)}_{\mu\nu}=\tilde {\cal R}_{\mu\nu}-2\alpha\tilde\nabla_\mu\tilde\nabla_\nu\varphi-4\alpha^2\partial_\mu\varphi\partial_\nu\varphi,\end{equation}
\begin{equation}{\cal R}_{55}^{(5)}=\tilde\nabla_\lambda\Gamma^\lambda_{55}-\Gamma^5_{5\lambda}\Gamma^\lambda_{55},\end{equation}
\begin{equation} {\cal R}_{55}^{(5)}=e^{4\alpha\varphi}[-2\alpha\tilde\Box\varphi-4\alpha^2(\tilde\partial\varphi)^2],\end{equation}
where $\tilde{\Box}\varphi \equiv \tilde{g}^{\mu\nu}\tilde{\nabla}_{\mu}\tilde{\nabla}_{\nu}\varphi$.
The Ricci scalar is then given by
\begin{equation}{\cal R}^{(5)}=\tilde {\cal R}-4\alpha\tilde\Box\varphi-8\alpha^2(\tilde\partial\varphi)^2.\end{equation}

Finally, we express $\tilde{\mathcal{R}}$ and $\tilde{\Box}\varphi$ in terms of the Einstein-frame metric $g_{\mu\nu}^{(E)}$, related by $\tilde{g}_{\mu\nu} = \Omega^{2} g_{\mu\nu}^{(E)}$ with conformal factor $\Omega = e^{-\alpha\varphi}$. In $D=4$ spacetime dimensions, the standard Weyl transformation identities are
\begin{align}\tilde {\cal R}&=\Omega^{-2}[R^{(E)}-6\Omega^{-1}\Box_E\Omega], \\
\tilde\Box\varphi&=\Omega^{-2}[\Box_E\varphi+2\Omega^{-1}\partial\Omega\cdot\partial\varphi],\\
\Omega^{-1}\partial\Omega&=-\alpha\partial\varphi,\quad\Omega^{-1}\Box_E\Omega=-\alpha\Box_E\varphi+\alpha^2(\partial\varphi)^2. \end{align}
Consequently,
\begin{align}\tilde{ {\cal R}}&=e^{2\alpha\varphi}[{\cal R}^{(E)}+6\alpha\Box_E\varphi-6\alpha^2(\partial\varphi)^2],\\
\tilde\Box\varphi&=e^{2\alpha\varphi}[\Box_E\varphi-2\alpha(\partial\varphi)^2],\\
{\cal R}^{(5)}&=e^{2\alpha\varphi}[{\cal R}^{(E)}+2\alpha\Box_E\varphi-6\alpha^2(\partial\varphi)^2] \,, \end{align}
which reproduces~\eqref{eq:ricci_main} in the main text.

\section{Fading Black Hole Relations}
\label{app:b}

The metric and the dark dimension physical circle radius are
\begin{eqnarray}
 ds_5^2&=&e^{-2\alpha\varphi}ds_{4,E}^2+e^{4\alpha\varphi}dy^2, \qquad\alpha=\frac{1}{\sqrt6 M_p},\nonumber\\
 R&=&R_0e^{2\alpha\varphi}, \qquad M_p^2=2\pi R_0M_5^3.
\end{eqnarray}
The intrinsic Einstein-frame five-dimensional Planck mass $M_5$ is constant. Along $\varphi=\phi\cos\theta$, define $\beta=\cos\theta/\sqrt6$ (unprojected: $\beta_0=1/\sqrt6$). The Weyl conversion of 
the 5D Planck mass and the masses of KK excitations  gives
\begin{eqnarray}
 M_5(\phi)=M_5e^{-\beta\phi/M_p}, \qquad m_n(\phi)=\frac{|n|}{R_0}e^{-3\beta\phi/M_p}\, .
 \end{eqnarray}
 For the black hole mass and its radius we have
 \begin{eqnarray}
 M_{\rm PBH}(\phi)=M_{0}e^{-\beta\phi/M_p},\qquad
  r_{\rm PBH}(\phi)=r_s \, e^{+\beta\phi/M_p}\, .
 \end{eqnarray}
The 5D Schwarzschild relations are~\cite{Anchordoqui:2001cg}  
\begin{equation}
 M_{\rm PBH}=3\pi^2 M_{5}^3r_{\rm PBH}^2,\quad {\cal S}_{ BH}=4\pi^3 M_{5}^3r_{\rm PBH}^3=\frac{4}{3\sqrt3}\left(\frac{M_{\rm PBH}}{M_{5}}\right)^{3/2},\quad T_{H}=\frac{1}{2\pi r_{\rm PBH}}\, ,
\end{equation}
where $T_H$ is the Hawking temperature.
Thus, the black hole mass and temperature decrease, while the radius increases. However, the entropy stays constant, {\it viz.} ${\cal S}_{ BH}(\phi)={\cal S}_{BH,0}$. Table~\ref{tabla:3} summarizes the quintessence fading.

\begin{table}
\caption{Evolution of the 5D Planck scale and black hole properties during the adiabatic quintessence fading phase. \label{tabla:3}}
  \begin{tabular}{cc}
    \hline \hline ~~~~~~~~~~~~~~~~~~~~~~~Quantity~~~~~~~~~~~~~~~~~~~~~~~ & ~~~~~~~~~~~~~~~~~~~~~~~Adiabatic fading~~~~~~~~~~~~~~~~~~~~~~~ \\ 
\hline
5D Planck scale & decreases \\
Black hole mass & decreases \\
Black hole  radius & increases \\
Black hole temperature & decreases \\
Black hole entropy & constant \\
\hline \hline
\end{tabular}\end{table}

\end{document}